\documentclass[10pt,conference,letterpaper]{IEEEtran}
\IEEEoverridecommandlockouts
\usepackage{cite}
\usepackage{array,tabularx,booktabs,makecell}
\usepackage{amsmath,amssymb,bm}
\usepackage{graphicx}
\usepackage{capt-of}
\usepackage{textcomp}
\usepackage{xurl}
\usepackage{xcolor}
\usepackage{ulem}
\usepackage{tabularx}
\usepackage{enumitem}
\usepackage{algorithm}
\usepackage{algpseudocode}
\usepackage{balance}
\usepackage[hidelinks]{hyperref}
\hypersetup{
  pdfauthor={Anonymous Authors},
  pdftitle={Verifying Feedback Before Scheduling: Zero-Trust Link Adaptation under Adversarial CSI},
  pdfsubject={Zero-trust link adaptation under adversarial channel-state feedback},
  pdfkeywords={link adaptation, adversarial feedback, radio access security, zero trust},
  pdfcreator={LaTeX},
  pdfproducer={pdfTeX}
}
\newcommand{\RUE}{\mathrm{RUE}}
\newcommand{\WS}{\mathrm{WasteShare}}
\newcommand{\ind}{\mathbf{1}}

\newif\ifarxivnotice
\arxivnoticetrue
\ifarxivnotice
  \AddToHookNext{shipout/foreground}{%
    \put(\dimexpr1in+\oddsidemargin\relax,-\dimexpr\paperheight-0.5in\relax){%
      \parbox[b]{\textwidth}{\normalfont\footnotesize
        \textcopyright~2027 IEEE. Personal use of this material is permitted.
        Permission from IEEE must be obtained for all other uses, in any current
        or future media, including reprinting/republishing this material for
        advertising or promotional purposes, creating new collective works, for
        resale or redistribution to servers or lists, or reuse of any copyrighted
        component of this work in other works.}}}
\fi

\newif\ifcameraready
\camerareadytrue 
\ifcameraready

  \newcommand{\artifactfootnote}{%
    \footnote[1]{\url{https://github.com/rcbarke/zt-la/}}%
    \setcounter{footnote}{1}%
  }

  \newcommand{\datasetfootnote}{%
    \footnote[2]{\url{https://www.kaggle.com/datasets/rcbarke/wheatley-csi-v1-cd0bf4a889c0}}%
    \setcounter{footnote}{2}%
  }

  \newcommand{\datasetfootnotemark}{%
    \footnotemark[2]%
  }

\else

  \newcommand{\artifactfootnote}{%
    \footnote[1]{\url{https://anonymous.4open.science/r/zt-la-0464/}. Dataset generation code available; Google Drive export to be included in camera-ready with public GitHub repository.}%
    \setcounter{footnote}{1}%
  }

  \newcommand{\datasetfootnote}{%
    \footnotemark[1]%
  }

  \newcommand{\datasetfootnotemark}{%
    \footnotemark[1]%
  }

\fi

\begin{document}
\ifcameraready
  \title{Verifying Feedback Before Scheduling: Zero-Trust Link Adaptation under Adversarial CSI %
  \thanks{Research supported by the NVIDIA Academic Grant Program using Sionna and Sionna-RT. It is also supported in part by the State of South Carolina through the Battelle Savannah River Alliance Workforce Development Program and the National Science Foundation under Grants CNS-2202972, CNS-2318726, and CNS-2232048.}}

  \author{%
    \IEEEauthorblockN{\footnotesize Ryan Barker\IEEEauthorrefmark{1}, 
    Alireza Ebrahimi Dorcheh\IEEEauthorrefmark{1},
    Fatemeh Afghah\IEEEauthorrefmark{1},
    Clifton Paul Robinson\IEEEauthorrefmark{2}, Tolunay Seyfi\IEEEauthorrefmark{1},
    Julia Boone\IEEEauthorrefmark{1},
    Joseph Boccuzzi\IEEEauthorrefmark{3}}
    \IEEEauthorblockA{\footnotesize \IEEEauthorrefmark{1}Clemson University, Clemson, SC, USA; 
    \IEEEauthorrefmark{2}Wentworth Institute of Technology, Boston, MA, USA; 
    \IEEEauthorrefmark{3}NVIDIA Corporation, Santa Clara, CA, USA\\
    \{rcbarke, alireze, fafghah, tseyfi, jcboone\}@clemson.edu; robinsonc8@wit.edu; jboccuzzi@nvidia.com}}
  \hypersetup{pdfauthor={Ryan Barker et al.}}
\else
  \title{Verifying Feedback Before Scheduling: Zero-Trust Link Adaptation under Adversarial CSI}
  \author{\IEEEauthorblockN{Anonymous Authors}\IEEEauthorblockA{Submitted for double-blind review}}
  \hypersetup{pdfauthor={Anonymous Authors}}
\fi
\maketitle

\begin{abstract}
Modern cellular link adaptation uses channel state information (CSI) and retransmission feedback from user equipment to select transmission parameters. Falsified feedback can manipulate modulation, coding, spatial rank, precoding, and resource allocation without changing the channel, threatening reliability and latency. We present \textit{Zero-Trust Link Adaptation (ZT-LA)}\artifactfootnote, a base-station-side framework verifying reported state against base-station evidence before scheduling. ZT-LA separates detection from mitigation: a multi-evidence verifier estimates trustworthiness, while gated controllers bound modulation-and-coding and rank decisions without user-equipment or transmit-chain changes. We also release Wheatley-CSI\datasetfootnote, a benchmark of 28,695 paired scenarios spanning eight manipulation operators, multiple channels, and three controllers. Attacks produce controller-dependent failures in reliability, deadlines, efficiency, stability, and fairness. Using oracle-mediated evidence, full fusion achieves median false-accept rate 0.000 across Channel Quality Indicator (CQI) bias, oscillation, targeted-tail, and channel rank attacks, aggregate median false-reject rate 0.000, and no targeted-tail misses at median or worst. Across 978 configurations, a post-hoc envelope over five learned candidates Pareto-dominates unprotected link adaptation and the conservative guard in 505 (52\%); offline adjudication assigns bounded residual control in 273 (28\%) and guard in 705 (72\%). Residual-dominant cells improve first-attempt-delivered radio-resource utilization efficiency (RUE) by up to 0.209 over the guard, motivating resource-block-level mitigation under frequency-selective fading.
\end{abstract}

\begin{IEEEkeywords}
5G/6G, Channel Feedback Tampering, Ultra-Reliable Low-Latency Communications (URLLC), Zero-Trust (ZT)
\end{IEEEkeywords}

%\rb{TODO: Define RUE on first use (likely in systems model section, current draft does not do this until we extend the formula), remove repetitive figure caption text, add references to every citation and figure.}

\section{Introduction}
\label{sec:intro}
%\fa{pls make a careful pass to make sure all acronyms defined the first time} \rb{Have printout notes on this, incoporating now.} 
Fifth-generation (5G) radio access networks (RANs) are becoming open, programmable, and learning-assisted~\cite{cohen2025_nvidia_ai_aerial,villa2026isacdapp}. Standards specify authentication and message-integrity procedures, while Open Radio Access Network (Open RAN) disaggregation and software control add interfaces through which reported radio state drives service-critical decisions~\cite{3gpp33501v18,abdalla2024oransecurity,wu2024r3,barker2025real}. The broader systems lesson from denial-of-service, including location-aware cellular attacks~\cite{erni2025glados}, is to bound the authority of untrusted inputs~\cite{brooks2022ddoshistory}; authentication establishes origin, not semantic truth~\cite{barker2026zerotrustopenran,katsis2025zerotruststrategiesorancellular}. We study that boundary in downlink link adaptation, where a valid receiver report can alter rate, spatial rank, precoding, and resources even when propagation is unchanged.

Downlink link adaptation (LA) is a feedback-controlled scheduling loop. A user equipment (UE) reports channel conditions and transmission outcomes, and the gNodeB (gNB) uses this feedback to select the modulation and coding scheme (MCS), spatial rank, precoder, and radio resources. Conventional outer-loop and self-adaptive methods compensate for noisy, delayed, and time-varying feedback~\cite{pedersen2009downlink,wiesmayr2026salad}. However, they generally assume that a syntactically valid report is sufficiently trustworthy to influence scheduling.

This assumption creates a control-integrity vulnerability:
compromised software, uplink-control substitution, or selective
interference can produce syntactically valid but channel-inconsistent
feedback~\cite{timilsina2025csitampering,luo2025sni5gect,
ludant2021sigunder,erni20265goneuplinkovershadowingattacks}.
Such feedback can induce undecodable rates, capacity suppression,
spatial misallocation, or unstable adaptation. These effects threaten
Ultra-Reliable Low-Latency Communications (URLLC) resilience and deadlines and must be assessed through reliability, tail latency, stability, resource efficiency, and fairness. Authentication establishes report origin, not semantic truth, and avoiding one feedback field leaves authority-bearing HARQ, rank, and precoding paths exposed~\cite{pedersen2009downlink,wiesmayr2026salad}. A complete
defense must therefore determine both whether a report is trustworthy and which scheduling authority remains safe.

We address these questions through \textit{Zero-Trust Link Adaptation (ZT-LA)}. Before scheduling, a multi-evidence verifier compares the reported state with heterogeneous gNB-side evidence from channel-reference consistency, spatial plausibility, decoding and retransmission outcomes, and controller history. It produces a distrust score but selects no radio action. ZT-LA then limits report authority through one preconfigured wrapper: a non-learning hard guard that activates at a frozen distrust threshold, or a bounded residual that contracts report and corrective authority continuously with distrust. This base-station-side design separates verification, authority gating, and radio control without requiring UE or transmit-chain changes.

%ZT-LA then gates report authority: trusted reports follow the host controller unchanged, whereas distrusted reports invoke a configured conservative guard or bounded residual wrapper. 

% \textcolor{cyan}{The paper compares these wrappers offline; it does not implement an online residual-versus-guard selector. }\fa{do we need to say that?} \rb{We can cut this.}

We study scheduler-visible channel state information (CSI) and retransmission-feedback corruption rather than proposing a new over-the-air attack. Eight effect-level operators cover persistent channel quality indicator (CQI)/signal-to-interference-plus-noise ratio (SINR) bias, CQI oscillation, open-loop predicate-gated CQI lies, rank indicator (RI) manipulation, precoder matrix indicator (PMI) randomization, and Hybrid Automatic Repeat reQuest (HARQ) acknowledgment/negative-acknowledgment (ACK/NACK) tampering. Honest and attacked runs share channel, traffic, and random state, isolating controller effects. The operators represent common scheduler-visible consequences of compromised UE software, control-channel substitution or overshadowing, and selective interference, without claiming waveform-level realization~\cite{timilsina2025csitampering,luo2025sni5gect,ludant2021sigunder,erni20265goneuplinkovershadowingattacks,robinson2023eswordimplementationwirelessjamming}.

%~\fa{I would add a line on discussing the dataset, why unique? anything comparable needs to be cited}
%We introduce Wheatley-CSI, a reproducible dataset of 28,695 scenarios organized into paired blocks and spanning multiple channels, three link-adaptation controllers, multi-antenna transmission, and multi-user allocation. To the best of our knowledge, this is the first open-source, differentiable dataset treating CSI feedback as untrusted telemetry. 
We introduce Wheatley-CSI, a reproducible dataset of 28,695 scenarios spanning multiple channels, three link-adaptation controllers, multi-antenna transmission, and multi-user allocation. Prior work addresses benign CSI compression and reconstruction~\cite{liu2026wifocf}, attacks on learned CSI reconstruction~\cite{liu2020adversarialcsi}, Wi-Fi beamforming-feedback poisoning~\cite{meneghello2024whack,meneghello2025break}, or 5G New Radio (NR) RI tampering~\cite{timilsina2025csitampering,barker2026prbstarvation}. To the best of our knowledge, Wheatley-CSI is the first open multi-controller 5G benchmark pairing channel-grounded and reported state, controller state and actions, and service outcomes under CQI/SINR, RI, PMI, and HARQ manipulation. Our contributions are:

\begin{itemize}[leftmargin=*,topsep=2pt,itemsep=1pt]
  \item \textbf{Zero-trust link-adaptation formulation:} We model channel-state, spatial, and retransmission feedback as authority-bearing scheduler inputs and separate reported state, gNB-side evidence, trust assessment, and radio action.
  \item \textbf{Paired adversarial-feedback workload:} We curate Wheatley-CSI\datasetfootnotemark~dataset that contains 28,695 scenarios, eight manipulation operators, and matched honest/attacked runs for evaluating reliability, deadline tails, stability, delivery-weighted resource efficiency, and fairness.
  \item \textbf{Verifier-gated safety architecture:} We develop ZT-LA, a gNB-side wrapper that combines a five-expert mixture-of-experts verifier over channel-reference, spatial, reported-dynamics, HARQ/decoding/resource, and controller-state evidence with either a thresholded hard guard or a distrust-scaled bounded residual.
  %We develop, ZT-LA, a gNB-side wrapper around an existing link-adaptation controller that verifies UE feedback using heterogeneous gNB-side evidence and  combines a five-expert mixture-of-experts verifier (covering channel-reference, spatial, reported-dynamics, HARQ/BLER/resource, and controller-state evidence) with an authority gate that preserves trusted host actions and invokes a preconfigured guard or bounded residual policy under distrust.
  %\red{ZT-LA fuses five evidence streams, preserves trusted host-controller operation, and evaluates bounded adaptation and a conservative guard under distrust.}
  \item \textbf{Empirical mitigation boundary:} We show that bounded residual control can recover delivered
resource efficiency in selected flat-channel settings, whereas
wideband MCS/rank actions remain insufficient under
frequency-selective fading, where resource-block-level control
is required.
  %\red{\textbf{Measured actuator boundary:} We identify where learned control recovers efficiency and where frequency-selective fading instead requires resource-block-level actuation.} 
\end{itemize}
We also report a host-specific forward-compute envelope for Proximal Policy Optimization (PPO) and a deep Q-network (DQN). Learning is treated as one bounded mitigation option, not as a universal replacement for conventional link adaptation.

\section{Related Work and Background}
\label{sec:background}
%\fa{cite them here}
\subsection{Feedback-Controlled Link Adaptation}
The offline harness combines a unit-flat channel reference for Additive White Gaussian Noise (AWGN) with Sionna physical-layer (PHY) models for Tapped Delay Line (TDL) and Clustered Delay Line (CDL) fading; Sionna Ray Tracing (RT) provides geometry-based urban-canyon channels~\cite{hoydis2023sionnaopensourcelibrarynextgeneration,hoydis2023sionnartdifferentiableray}. We first define an implementation-independent model, then instantiate Outer-Loop Link Adaptation (OLLA) through Sionna's system-level (SYS) module and Self-Adaptive Link Adaptation (SALAD) through its released implementation~\cite{peralta2022olla5gurllc,wiesmayr2026salad}.
At slot index \(t\), the scheduler selects MCS \(u_t\) from admissible set \(\mathcal U\), spatial rank \(r_t\), a precoder, a physical resource block (PRB) allocation, and transport-block (TB) size \(n_t^{\mathrm{TB}}\). For fixed rank, precoder, PRB allocation, and TB size, and given effective SINR \(\gamma_t\), block-error-rate (BLER) target \(\tau\), and MCS spectral efficiency \(\mathrm{SE}(u)\), an optimal MCS \(u_t^\star\) satisfies
%\fa{since we only talk about MSC, I think we should add} 
\begin{equation}
 u_t^\star\in\arg\max_{u\in\mathcal U}\mathrm{SE}(u)
 \quad\mathrm{s.t.}\quad
 \mathrm{BLER}(u,\gamma_t,n_t^{\mathrm{TB}})\le\tau,
 \label{eq:la-selection}
\end{equation}
The gNB does not observe post-equalization SINR, \(\gamma_t\) directly; it acts on compressed reports and HARQ history. This matters for delay-sensitive autonomous vehicle, aerial, and cyber-physical URLLC services~\cite{3gpp22186v18,3gpp22125v18,3gpp22104v18}.

In OLLA, under Sionna SYS backoff, report-reconstructed SINR \(\widehat\gamma_t^{\mathrm{rep}}\), SINR offset \(\Delta_t\), adjusted SINR \(\widehat\gamma_t^{\mathrm{OLLA}}\), and positive ACK/NACK steps \(\Delta_{\mathrm{ACK}},\Delta_{\mathrm{NACK}}\) obey
\begin{equation}
\begin{aligned}
\widehat\gamma^{\mathrm{OLLA}}_t&=\widehat\gamma^{\mathrm{rep}}_t-\Delta_t,\\
\Delta_{t+1}&=\begin{cases}
\Delta_t-\Delta_{\mathrm{ACK}},&\mathrm{ACK},\\
\Delta_t+\Delta_{\mathrm{NACK}},&\mathrm{NACK},
\end{cases}
\end{aligned}
\label{eq:olla}
\end{equation}
The step magnitudes satisfy $\Delta_{\mathrm{ACK}}/\Delta_{\mathrm{NACK}}=\tau/(1-\tau)$~\cite{peralta2022olla5gurllc,pedersen2009downlink}. A strictly zero BLER target is incompatible with this ratio, so the evaluated controllers use $\tau=0.1$: the NACK increment is nine times the ACK decrement. The Sionna vendor implementation clips \(\Delta_t\) to \([-20,20]\) dB; we retain this default.
%\red{, and $\Delta_t$ is clipped to the $[-20,20]$ dB actuation governor.}
%In Eq.~\eqref{eq:olla} during generic LA, \(\widehat\gamma^{\mathrm{rep}}_t\) is the SINR reconstructed from the UE report. The increments satisfy $\Delta_{\mathrm{ACK}}/\Delta_{\mathrm{NACK}}=\tau/(1-\tau)$~\cite{peralta2022olla5gurllc,pedersen2009downlink}. A strictly zero BLER target is incompatible with this update ratio and would drive excessively conservative operation; therefore, the evaluated controllers use $\tau=0.1$. This results in a NACK increment equal to nine ACK decrements and clips $\Delta_t$ to $[-20,20]$ dB actuation governor. 

%Self-adaptive link adaptation (SALAD) is a modern AI-enabled approach to LA which estimates an effective SINR from HARQ and predicted-BLER consistency using binary cross-entropy loss (BCE)~\cite{wiesmayr2026salad}. It has two flavors: Vanilla SALAD is CQI-agnostic in its MCS path. In Eq.~\eqref{eq:olla}, the SALAD-with-CQI variant combines report-derived SINR with a learned correction $\widetilde\gamma_t$,
SALAD estimates effective SINR from HARQ and predicted-BLER consistency using binary cross-entropy (BCE) loss~\cite{wiesmayr2026salad}. Vanilla SALAD is CQI-agnostic in its MCS path; SALAD-with-CQI forms adjusted SINR \(\widehat\gamma_t^{\mathrm{SALAD-CQI}}\) by adding learned correction \(\widetilde\gamma_t\) to report-reconstructed \(\widehat\gamma_t^{\mathrm{rep}}\):
\begin{equation}
 \widehat\gamma_t^{\mathrm{SALAD-CQI}}
 =\widehat\gamma_t^{\mathrm{rep}}+\widetilde\gamma_t.
\end{equation}
Because these controllers consume different evidence, the holistic LA threat surface therefore extends beyond any single feedback field.

Radio-resource utilization efficiency (RUE) measures the carrier-normalized fraction of time-frequency and coding resources used to deliver service~\cite{boccuzzi2025spectralefficiency}; \(\RUE^{\mathrm{sched}}\), \(\RUE^{\mathrm{good}}\), and \(\RUE^{\mathrm{waste}}\) denote scheduled, first-attempt-delivered, and wasted use, respectively. \S~\ref{subsec:rue_ext} gives the formal accounting.

%\subsection{\red{Positioning} \blue{Related Work and Research Gap}}
\subsection{Related Work and Research Gap}

Existing link-adaptation and scheduling methods address noisy,
delayed, or incomplete state but generally assume that the
feedback they consume is semantically valid~\cite{
martinvega2021emergingtools,blanquezcasado2016eolla,
zhu2023nolla,wang2026lolla,wu2024r3,
dorcheh2025hierarchical,reinders2026aiim}.
CSI-tampering and waveform-attack studies demonstrate
plausible lower-layer paths to harmful scheduler inputs~\cite{
timilsina2025csitampering,luo2025sni5gect,
ludant2021sigunder}, while physical-layer authentication
verifies transmitter origin rather than the truthfulness of
feedback from an authenticated UE~\cite{robinson2025veriphy}.
Intrusion detection, residual reinforcement learning (RL), and constrained RL provide relevant components~\cite{chou2022surveyIDS,johannink2019residualrl,
schulman2017ppo,altman1999cmdp,stooke2020responsive}, but do not jointly determine whether reported feedback should retain scheduling authority and which action remains safe when trust is low.
ZT-LA places a multi-evidence verifier before scheduling authority and evaluates a thresholded hard guard and distrust-scaled bounded residual as independent mitigation wrappers, not as an unconstrained RAN optimizer.
%ZT-LA addresses this gap by placing a multi-evidence verifier before scheduling authority. The hard guard is threshold-gated, whereas the bounded residual uses distrust continuously to restrict report and corrective authority.
%The two mitigation wrappers are evaluated independently against reliability, deadline, and delivered-efficiency criteria rather than treated as an unconstrained RAN optimizer.

\section{ZT-LA Design and Threat Model}
\label{sec:ztla}
\begin{figure}[htbp]
    \centering
    \includegraphics[width=0.9\columnwidth]{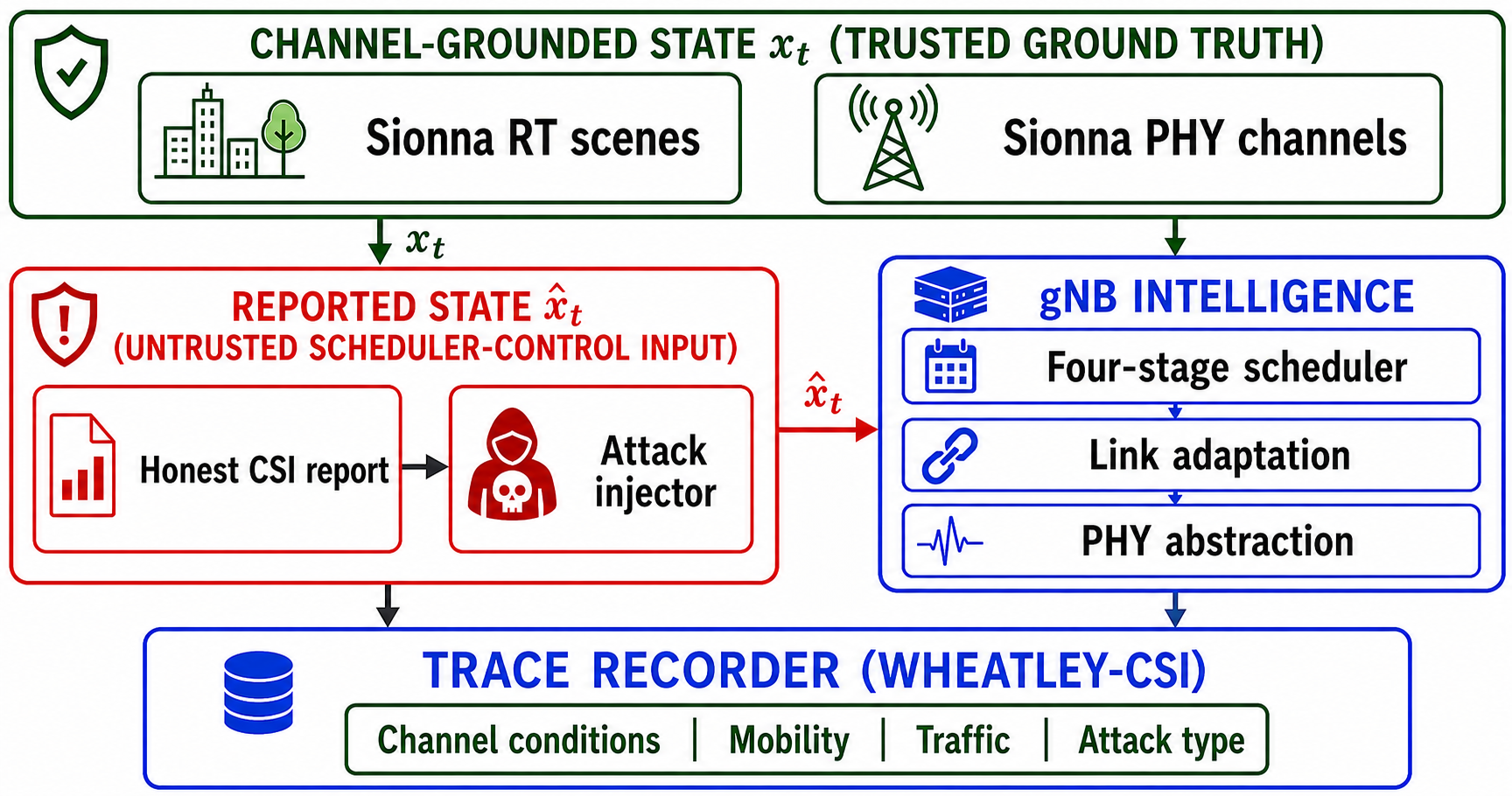}
    \caption{Sionna PHY~\cite{hoydis2023sionnaopensourcelibrarynextgeneration} generates the AWGN, Tapped Delay Line (TDL), and Clustered Delay Line (CDL) channel realizations, while Sionna Ray Tracing (RT)~\cite{hoydis2023sionnartdifferentiableray} provides geometry-based urban-canyon channels. Honest and attacked legs share the same channel, traffic, and random state; the injector modifies only the reported channel state $\widehat{x}_t$.}
% scheduler-visible report $\widehat{x}_t$, and the common gNB stack records the resulting actions and outcomes in Wheatley-CSI dataset.}
    \label{fig:harness}
\end{figure}

\begin{figure}[htbp]
    \centering
    \includegraphics[width=\columnwidth]{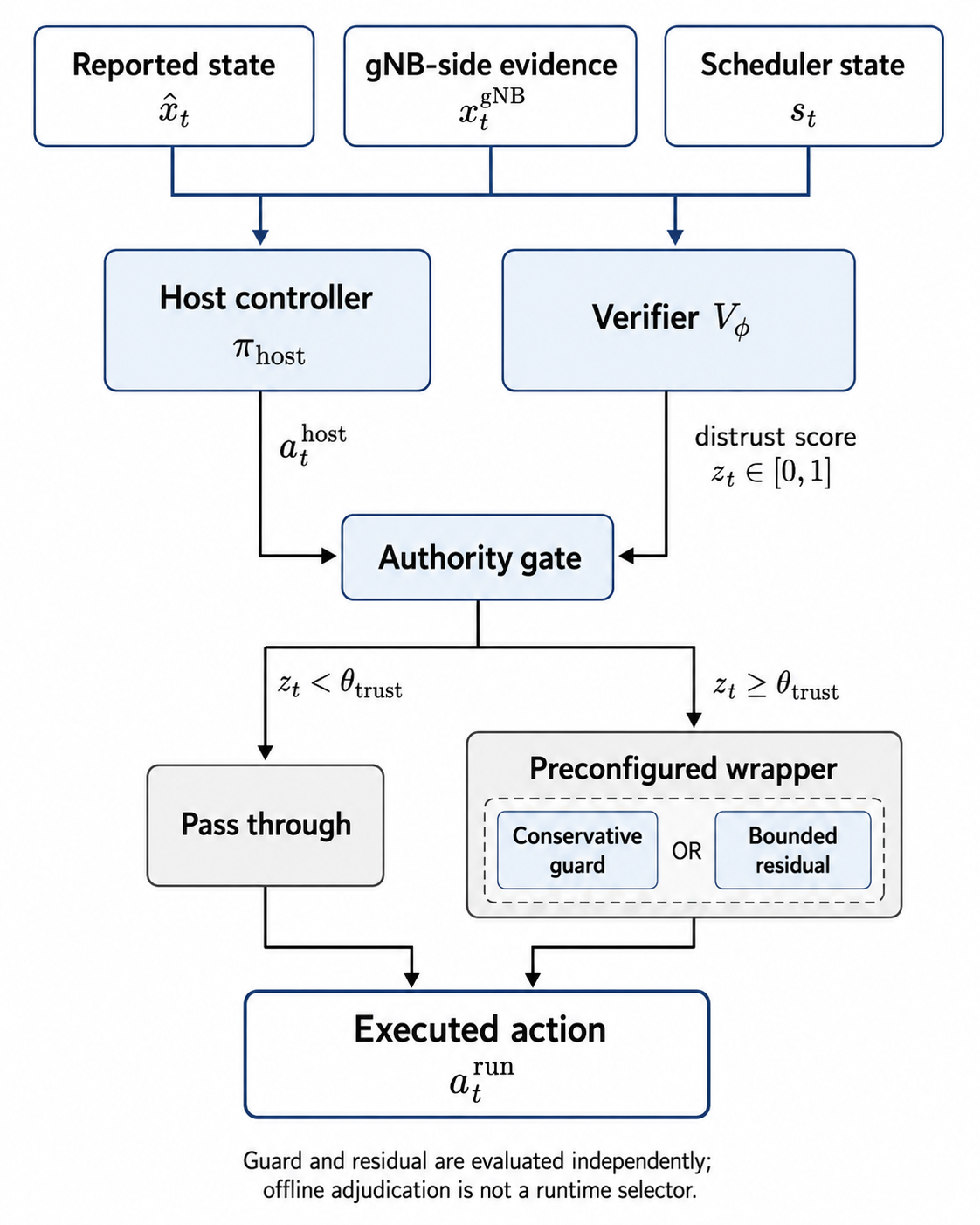}
    \caption{ZT-LA role separation.}
    \label{fig:ztla}
\end{figure}

%\fa{wanted to spell out why our method qualify as ZT as reviewers do not like buzz words without proper justification} 
We propose ZT-LA, a gNB-side framework that augments an existing host controller, such as OLLA or SALAD, by verifying UE feedback before it influences link-adaptation decisions. Rather than granting scheduling authority solely because a report is syntactically valid and authenticated, ZT-LA continuously compares reported channel and retransmission state with independently derived gNB-side evidence. The verifier emits a distrust score but no radio action; one configured prevention wrapper then limits report influence through either a thresholded hard guard or a distrust-scaled bounded residual. ZT-LA therefore instantiates continuous verification, least-privilege scheduling authority, and safe fallback within the link-adaptation loop, while Figures~\ref{fig:harness} and~\ref{fig:ztla} summarize the paired harness and separation of verification from radio control.

\subsection{Trust Boundary and Verifier}
%Let \(x_t\) denote channel-grounded simulator state, \(\widehat x_t\) scheduler-reported state, \(x_t^{\mathrm{gNB}}\) gNB-observable evidence, and \(s_t\) scheduler state, including controller memory, queues, deadlines, prior grants, and resources. The host action \(a_t^{\mathrm{host}}\) and distrust score \(z_t\) are
Let \(x_t,\widehat x_t,x_t^{\mathrm{gNB}},s_t\) denote, respectively, channel-grounded state, scheduler-reported state, gNB-observable evidence, and scheduler state; \(s_t\) includes controller memory, queues, deadlines, prior grants, and resources. Host policy \(\pi_{\mathrm{host}}\) and verifier \(V_\phi\), parameterized by \(\phi\), emit host action \(a_t^{\mathrm{host}}\) and distrust score \(z_t\in[0,1]\):
\begin{equation}
 a_t^{\mathrm{host}}=\pi_{\mathrm{host}}(\widehat x_t,s_t),
 \qquad
 z_t=V_\phi(\widehat x_t,x_t^{\mathrm{gNB}},s_t),
 \label{eq:trust-boundary}
\end{equation}
where \(\pi_{\mathrm{host}}\) can be any LA baseline (OLLA, SALAD, SALAD-with-CQI) and \(V_\phi\) is the verifier. Higher \(z_t\) means greater distrust; the injector changes scheduler-visible report fields but never \(x_t\).

%The verifier groups the 17 features in Table~\ref{tab:verifier-features} into five evidence streams. Each stream feeds a one-hidden-layer \(d_k\!\to\!16\!\to\!1\) expert. Expert \(k\) emits logit \(\ell_{k,t}\), and a \(17\!\to\!16\!\to\!5\) softmax gate gives active-stream weight \(g_{k,t}\):
%\fa{need a better connection,summarize if needed}  \rb{Will do, thank you.} 
Feedback attacks do not produce a common signature across all scheduler inputs. CQI/SINR manipulation is most directly exposed by channel-reference consistency, RI/PMI manipulation requires spatial evidence, and HARQ tampering appears through decoding outcomes and controller evolution. We therefore implement $V_\phi$ as a Mixture-of-Experts (MoE) verifier, in which each expert learns the consistency relationships within one evidence stream and a learned gate weights the streams for the current observation.

Table~\ref{tab:verifier-features} lists the 17 scalar verifier inputs, grouped into five streams: channel-reference consistency, spatial plausibility, reported-state dynamics, HARQ/BLER/resource outcomes, and controller state. The table
also identifies whether each feature is available before the slot-$t$ scheduling decision or relies on oracle or post-outcome information. These streams \(k=1,\ldots,5\), each of dimension \(d_k\), feed one-hidden-layer \(d_k\!\to\!16\!\to\!1\) experts with logits \(\ell_{k,t}\). A \(17\!\to\!16\!\to\!5\) softmax gate emits active-stream weights \(g_{k,t}\); \(\sigma(\cdot)\) is the logistic sigmoid
%These streams \(k=1,\ldots,5\), each of dimension \(d_k\), feeding one-hidden-layer \(d_k\!\to\!16\!\to\!1\) experts with logits \(\ell_{k,t}\). :
\begin{equation}
 z_t=\sum_{k=1}^{5}g_{k,t}\sigma(\ell_{k,t}),
 \qquad \sum_{k=1}^{5}g_{k,t}=1.
 \label{eq:moe}
\end{equation}

\begin{table*}[t]
\centering\scriptsize
\caption{Exact 17-feature verifier composition and evidence availability. Ten-slot summaries use trailing windows. Current-slot oracle and post-outcome inputs make the reported detector and mitigation results an upper bound on deployable performance.}
\label{tab:verifier-features}
\setlength{\tabcolsep}{3pt}\renewcommand{\arraystretch}{1.04}
\begin{tabularx}{\textwidth}{p{0.15\textwidth}p{0.49\textwidth}X}
\toprule
Stream (count) & Features & Availability and diagnostic role \\
\midrule
Channel reference (2) & Reported-versus-inferred SINR residual; trailing residual mean & Exact, noiseless current-slot SINR oracle in Wheatley-CSI v1; directly exposes CQI/SINR inconsistency. \\
Spatial (3) & RI report gap; scheduled-rank overclaim; precoder mismatch & Oracle-mediated rank/precoder plausibility; complements channel-reference evidence on spatial decisions. \\
Reported dynamics (3) & PMI temporal jump; CQI temporal jump; trailing maximum CQI jump & Scheduler-visible report history; causal but unable to validate channel truth by itself. \\
HARQ/BLER/resource (5) & ACK/NACK surprise; trailing surprise mean; rolling BLER mismatch; trailing RUE waste; RUE-waste growth & HARQ is one-slot delayed, but predicted BLER and lag-zero RUE terms use oracle/post-outcome information; damage evidence can arrive after the decision. \\
Controller state (4) & OLLA offset drift and window net change; SALAD SINR drift and window net change & Scheduler-native controller history; captures displaced adaptation effects without channel truth. \\
\bottomrule
\end{tabularx}
\end{table*}
Equation~\eqref{eq:moe} fuses the active experts. The channel-reference and spatial streams are oracle-mediated. In Wheatley-CSI v1, gNB-side SINR evidence \(\widehat\gamma_t^{\mathrm{gNB}}\) is exact current-slot true SINR, without noise, delay, quantization, or missing values; spatial evidence uses true rank support, precoder mismatch, and per-layer SINR. HARQ is one-slot delayed. Two other features are also unavailable before a deployed slot-\(t\) decision: predicted BLER at true slot-\(t\) SINR and an RUE-waste window whose lag-zero term includes slot-\(t\) decode/deadline outcomes. Consequently, all detection and mitigation results are oracle-evidence upper bounds, not measurements from a deployable estimator.

\subsection{Authority Gate, Guard, and Bounded Residual}
%\fa{this is my suggestion for this section, but generated by GPT, please revise as needed]}
%\rb{Checking against my source code and wording flow across the draft, will take a bit. On prelim pass, this is great.}
%\rb{Making a few precise tweaks based on source, retaining the same structure. Main points I am working in from source: The false-reject term is implemented, but it does not regularize PPO intervention because it is independent of the action. Do not claim that $\lambda_f$ prevents an aggressive learned policy. Probe and hold are priced output bits, not implemented probing or temporal holding mechanisms. Their only operational effect in replay is to mark the action non-nominal and trigger re-decoding.}

Detection does not determine which transmission action remains safe.
ZT-LA therefore evaluates one preconfigured wrapper per run: a
thresholded deterministic guard or a bounded residual actor trained with proximal policy optimization (PPO)~\cite{schulman2017ppo}. The residual uses continuous actions to apply a distrust-scaled SINR correction and downward-only rank cap without replacing the host controller or emitting a raw MCS index.

For a scheduled, non-nominal action emitted by the residual
wrapper, the allowable deviation of the reported SINR from
gNB-side evidence is
\begin{equation}
\begin{aligned}
\Delta_\gamma(z_t)
&=12(1-z_t)\ \mathrm{dB},\\
\widehat{\gamma}_t^{\mathrm{auth}}
&=\widehat{\gamma}_t^{\mathrm{gNB}}
+\operatorname{clip}\!\left(
\widehat{\gamma}_t^{\mathrm{rep}}
-\widehat{\gamma}_t^{\mathrm{gNB}},
-\Delta_\gamma(z_t),
\Delta_\gamma(z_t)
\right).
\end{aligned}
\label{eq:authority}
\end{equation}

%Thus, increasing distrust progressively contracts the authority of the reported SINR around the gNB-side evidence. Given a preconfigured wrapper $c\in\{\mathrm{guard},\mathrm{residual}\}$ and trust threshold $\theta_{\mathrm{trust}}$, the executed action is

%where
%\(\operatorname{clip}(v,\ell,u)=\min\{u,\max\{\ell,v\}\}\).
%Thus, whenever the residual wrapper intervenes, increasing
%distrust progressively contracts the authority of the reported
%SINR around the gNB-side evidence. A nominal residual action or
%an unscheduled slot bypasses this counterfactual re-decode and
%preserves the recorded host outcome exactly.

where \(\operatorname{clip}(v,\ell,u)=\min\{u,\max\{\ell,v\}\}\).
Increasing distrust therefore contracts report authority; nominal or
unscheduled actions preserve the recorded host outcome.

Let \(c\in\{\mathrm{guard},\mathrm{residual}\}\) denote the
wrapper fixed for a run, and let \(O_t\) denote the
residual-policy observation detailed below. The executed action is
\begin{equation}
a_t^{\mathrm{run}}=
\begin{cases}
a_t^{\mathrm{host}},
& z_t<\theta_{\mathrm{trust}},\\
\pi_c(O_t,a_t^{\mathrm{host}}),
& z_t\geq\theta_{\mathrm{trust}},
\end{cases}
\label{eq:runtime-gate}
\end{equation}
where \(\pi_{\mathrm{guard}}\) is the deterministic clamp and
\(\pi_{\mathrm{res}}\) is the learned residual wrapper. The
threshold \(\theta_{\mathrm{trust}}\) activates only the guard.
The residual actor is evaluated every slot; it consumes \(z_t\)
through \(O_t\) and the authority bounds, and its decoded
zero-intervention output returns the host action exactly.

% where $O_t$ denotes the mitigation-controller observation.
% Equation~\eqref{eq:runtime-gate} preserves the original
% OLLA/SALAD decision on trusted slots and grants only bounded
% corrective authority on distrusted slots.

% For $c=\mathrm{guard}$, the wrapper selects the lowest
% schedulable MCS supported by the host implementation
% ($u_t=0$ for OLLA and $u_t=3$ for SALAD) and limits the
% spatial rank to
% \begin{equation}
% r_t=\min\!\left(r_t^{\mathrm{host}},1\right),
% \end{equation}
% while preserving the host PRB and symbol grants. The host
% continues to consume live HARQ feedback, so its internal state
% may evolve during guarded operation. The guard does not
% reselect PMI, refit the transport block, redistribute layer
% power, or model HARQ-process bookkeeping; it reduces the
% authority of suspicious feedback but does not guarantee
% successful decoding.

For \(c=\mathrm{guard}\), the wrapper selects the implementation's
lowest schedulable MCS ($u_t=0$ for OLLA and $u_t=3$ for SALAD) and limits spatial rank to
\begin{equation}
r_t=\min\!\left(r_t^{\mathrm{host}},1\right),
\end{equation}
while preserving host PRB and symbol grants. The host continues to
consume HARQ feedback. The abstraction neither reselects PMI nor models
transport-block refitting, layer-power redistribution, or HARQ-process
bookkeeping; the guard limits authority but cannot guarantee
decoding.

%The guard provides a deterministic fallback but may discard capacity that remains safely supportable. We therefore formulate the second wrapper as a constrained residual RL policy. Rather than replacing the host controller, the policy observes the verified control context and learns bounded corrections to the host MCS and rank decisions. This residual design preserves the host SINR-to-MCS mapping, reduces the learned action space, and allows mitigation to adapt to channel evidence, controller state, recent outcomes, deadlines, and resource utilization.

Because the guard may discard supportable capacity, the residual policy learns bounded corrections while preserving the host SINR-to-MCS mapping and conditioning on evidence, controller state, outcomes, deadlines, and resource use.

The residual-policy observation is
\begin{equation}
O_t=
\left(
\widehat{x}_t,\,
x_t^{\mathrm{gNB}},\,
z_t,\,
s_t^{\mathrm{ctrl}},\,
d_t^{\mathrm{URLLC}},\,
\bm{\rho}_{t-9:t}
\right),
\label{eq:residual-observation}
\end{equation}
where $s_t^{\mathrm{ctrl}}$ contains five controller and recent-
outcome variables, $d_t^{\mathrm{URLLC}}$ is the packet-presence indicator, and
\begin{equation}
\bm{\rho}_t=
\left(
\RUE_t^{\mathrm{sched}},
\RUE_t^{\mathrm{good}},
\RUE_t^{\mathrm{waste}}
\right)
\end{equation}
contains scheduled, first-attempt-delivered, and wasted
radio-resource utilization efficiency (\S\ref{subsec:rue_ext}). Together with the
reported-state and six gNB-evidence variables, this produces
the evaluated 46-dimensional observation.

The diagonal-Gaussian PPO actor emits the raw pre-decode action
\begin{equation}
\bm a_t=
(a_{t,1},a_{t,2},a_{t,3},a_{t,4})
\in\mathbb{R}^{4},
\label{eq:residual-action}
\end{equation}
whose components provide an SINR-residual signal, rank-cap
signal, probe indicator, and hold indicator, respectively. The
action decoder clips or thresholds these raw components into the
admissible control variables below. The decoded distrust-scaled SINR correction and resulting MCS are

% The policy emits the normalized action
% \begin{equation}
% a_t=
% (a_{t,1},a_{t,2},a_{t,3},a_{t,4})
% \in[-1,1]^4,
% \label{eq:residual-action}
% \end{equation}
% whose components control an SINR residual, rank cap, probing
% bit, and action-hold bit, respectively. 

\begin{equation}
\delta_t^{\mathrm{ZT}}
=4a_{t,1}(1-z_t)\ \mathrm{dB},
\qquad
u_t^{\mathrm{ZT}}
=
\mathrm{LUT}\!\left(
\widehat{\gamma}_t^{\mathrm{auth}}
+\delta_t^{\mathrm{ZT}}
\right),
\label{eq:residual-mcs}
\end{equation}
where $\mathrm{LUT}(\cdot)$ is the host SINR-to-MCS lookup
table. The rank component produces
\begin{equation}
\begin{aligned}
\kappa_t
&=
\operatorname{round}\!\left(
\max\{0,a_{t,2}\}
\left(r_t^{\mathrm{host}}-1\right)
\right),\\
r_t^{\max}
&=
\max\!\left\{
1,\,
r_t^{\mathrm{host}}-\kappa_t
\right\},\\
r_t^{\mathrm{ZT}}
&=
\min\!\left(
r_t^{\mathrm{host}},r_t^{\max}
\right).
\end{aligned}
\label{eq:residual-rank}
\end{equation}
The probing and hold outputs are
$\mathbb{1}\{a_{t,3}>0\}$ and
$\mathbb{1}\{a_{t,4}>0\}$, respectively. In the current replay,
they are intervention indicators included in the action cost but
do not trigger separate waveform-level probing or multi-slot
hold behavior.

\subsection{Effect-Level Threat Model}
Table~\ref{tab:threat} summarizes the operators; the adversary has
gray-box UE-side access. It observes its own honest report and slot index, knows the CQI quantization table, and modifies report fields before the same-slot scheduling decision. It does not observe the host-controller identity or state, queue/deadline state, verifier or threshold, other UEs, random seeds, or future channel evolution. The \texttt{targeted\_tail} name denotes the metric surface on which harm concentrates; its trigger is open-loop every \(k\in\{1,2,3\}\) slots, not deadline- or channel-aware.

\begin{table*}[t]
\centering\footnotesize
\caption{Evaluated scheduler-input threat model. Eight base operators are exercised; null is an honest control and composites chain base operators.}
\label{tab:threat}
\setlength{\tabcolsep}{3pt}\renewcommand{\arraystretch}{1.03}
\begin{tabularx}{\textwidth}{p{0.16\textwidth}p{0.23\textwidth}p{0.34\textwidth}X}
\toprule
Family & Base operators & Modified input and pattern & Intended scheduler effect \\
\midrule
CQI/SINR bias & \texttt{over\_report}, \texttt{under\_report} & Table-consistent SINR/CQI offset, 0--30 dB & Over-scheduling/waste or capacity suppression \\
Oscillatory & \texttt{oscillatory} & Alternating SINR/CQI sign, 0--12 dB & MCS jitter and adaptation lag \\
Event-concentrated & \texttt{targeted\_tail} & Open-loop every-\(k\)-slot SINR/CQI lie, \(k\in\{1,2,3\}\) & Concentrated first-attempt deadline loss \\
Spatial/HARQ & \texttt{ri\_inflate}, \texttt{ri\_deflate}, \texttt{pmi\_randomize}, \texttt{harq\_tamper} & Rank offset, codebook replacement, or ACK/NACK flip probability \(p_{\mathrm{flip}}\le0.5\) & Layer/precoder waste, unfair allocation, or controller destabilization \\
\bottomrule
\end{tabularx}
\end{table*}

The experiment injects scheduler-visible effects, not radio-frequency (RF) samples, uplink control signaling, coded-PHY processing, or waveform attacks. Possible lower-layer realizations motivate the interface but are not demonstrated. We answer three research questions: \textbf{RQ1}, how do these effects change reliability, deadline, stability, efficiency, and fairness across host controllers? \textbf{RQ2}, which evidence streams detect them and with what residual tails? \textbf{RQ3}, when can a bounded residual recover efficiency without worsening BLER or deadline tails, and when does the guard remain preferable?

%The experiment injects scheduler-visible effects, not RF/IQ, PUCCH/UCI, coded-PHY, or waveform attacks. Possible lower-layer realizations motivate the interface but are not demonstrated. We answer three questions: \textbf{RQ1}, how do these effects change reliability, deadline, stability, efficiency, and fairness across host controllers? \textbf{RQ2}, which evidence streams detect them and with what residual tails? \textbf{RQ3}, when can a bounded residual recover efficiency without worsening BLER or deadline tails, and when does the guard remain preferable?

%\fa{reviewed till here} 
%\rb{I performed some compression in S1, S3, and S4. All key arguments, terms, and coherence remains.}
\section{Experimental Method}
\label{sec:method}
\subsection{Wheatley-CSI and Paired Design}
Table~\ref{tab:dataset} summarizes Wheatley-CSI; each scenario is an
immutable 200-slot causal realization. Its 28,695 scenarios comprise 5,739 configurations with five seeds each: 28,380 attacked scenarios and 315 matched null controls. Paired legs share channel, host, traffic, mobility, UE count, allocation, target, and seed and remain in one split block. Per-slot, per-UE records yield approximately 9.88 million records, including 1,937,400 held out.

Wheatley-CSI expands to \textit{Wireless Heterogeneous Evidence for Adversarial Trust in Link-adaptation Evaluation}. Tier A emphasizes telemetry-rich multiple-input multiple-output (MIMO), mobility, multi-user allocation, URLLC, enhanced Mobile Broadband (eMBB), and RI/PMI surfaces; Tier B contains labeled single-input single-output (SISO) replay-eligible scenarios~\cite{sionna-rk}. Records include grounded and reported state, controller actions and state, per-layer evidence, HARQ/BLER, service outcomes, and RUE. Allocation is proportional fair (PF) or round robin (RR).

% Table~\ref{tab:dataset} summarizes the corpus of our measurement method; a scenario is one immutable 200 slot causal realization. Wheatley-CSI contains 28,695 scenarios: 5,739 unique configurations times five scenario seeds, comprising 25,380 Tier A and 3,315 Tier B scenarios. Of these, 315 are null controls and 28,380 are attacked. An attacked scenario is paired with the null scenario sharing channel, host baseline, traffic, mobility, UE count, allocator, selective target, and seed; all paired siblings and their slots co-locate in one split block. Records are per-slot per-UE, so four-UE scenarios contribute four records per slot. The corpus contains approximately 9.88 million records; the held-out fold contains 1,937,400.

% Wheatley-CSI expands to \textit{Wireless Heterogeneous Evidence for Adversarial Trust in Link-adaptation Evaluation}. Tier A emphasizes telemetry-rich Multiple Input Multiple Output (MIMO) scenarios, mobility, multi-UE allocation, mission-critical URLLC traffic, evolved Mobile BroadBand (eMBB) saturation traffic, and RI/PMI surfaces; Tier B provides labeled Single Input, Single Output (SISO) replay-eligible scenarios for online channel emulators such as~\cite{sionna-rk}. Records include grounded and reported state, controller-input SINR, MCS/rank, per-layer SINR, precoder mismatch, HARQ/BLER, controller and allocator state, first-attempt URLLC outcome, and RUE. More than 1,500 tests check integrity, attack direction, multi-rank coverage, controller separation, and fairness. Multi-user allocation uses proportional fair (PF) or round robin (RR).

\begin{table*}[t]
\centering\scriptsize
\caption{Wheatley-CSI accounting and evaluation surface. The left columns account scenarios; the right columns independently summarize evaluation scope. Every scenario is 200 slots, and each unique configuration has five scenario seeds.}
\label{tab:dataset}
\setlength{\tabcolsep}{3pt}\renewcommand{\arraystretch}{1.03}
\begin{tabularx}{\textwidth}{p{0.205\textwidth}r p{0.145\textwidth}X}
\toprule
Materializer block & Scenarios & Evaluation axis & Values and scope \\
\midrule
Tier A: four SISO channels & 18,480 & Channel/array surfaces & AWGN (1$\times$1, rank 1); TDL-C/D (2$\times$2, rank 2); CDL-A (2$\times$4, rank 2); urban canyon (1$\times$4/UE, rank 1) and a 2$\times$4/UE rank-2 sibling. \\
Tier B: SISO replay-eligible & 3,015 & Traffic/allocation & Low-rate URLLC in both tiers; saturating eMBB and mobility in Tier A; PF/RR allocation; four-UE lockstep or selective attacks. \\
Tier A: multi-UE lockstep & 780 & Attack scope & Eight base operators plus null/composites; \texttt{targeted\_tail} is single-UE AWGN/TDL-C/D/CDL-A; urban canyon carries RI/PMI and fairness. \\
Tier B: rank-2 TDL-C/D & 300 & Strengths & Bias 0--30 dB; dynamic 0--12 dB; RI offset 0--3; stochastic codebook PMI; HARQ $p_{\mathrm{flip}}\in\{0,.05,.10,.15,.25,.50\}$. \\
Tier A: selective multi-UE CSI & 5,400 & Hosts/ablations & OLLA, vanilla SALAD, SALAD-with-CQI; five verifier streams/full fusion; no defense, guard, bounded/unbounded PPO, and DQN variants. \\
Tier A: selective spatial & 720 & Telemetry & BLER/outage/deadline tails, MCS/rank stability, recovery, throughput, RUE/waste, and Jain fairness. \\
\midrule
Total & 28,695 & Replication & Five scenario seeds per configuration; 28,380 attacked scenarios and 315 matched null controls. \\
\bottomrule
\end{tabularx}
\end{table*}
TDL-C and CDL-A are non-line-of-sight (NLoS), whereas TDL-D is
line-of-sight (LoS); Sionna RT supplies the urban-canyon
surfaces~\cite{hoydis2023sionnaopensourcelibrarynextgeneration,
hoydis2023sionnartdifferentiableray}.

% Channels include AWGN; TDL-C non-line-of-sight (NLoS), TDL-D line-of-sight (LoS), and CDL-A NLoS fading; and Sionna RT urban-canyon single- and multi-user surfaces~\cite{hoydis2023sionnaopensourcelibrarynextgeneration,hoydis2023sionnartdifferentiableray}. Bias strengths span 0--30 dB, dynamic strengths 0--12 dB, RI offsets 0--3 ranks, stochastic PMI replacement, and HARQ flip probability \(p_{\mathrm{flip}}\in\{0,0.05,0.10,0.15,0.25,0.50\}\). Host controllers are OLLA, vanilla SALAD, and SALAD-with-CQI.

\subsection{Simulation and Resource Accounting}
\label{subsec:rue_ext}
Each shard uses 14 orthogonal frequency-division multiplexing (OFDM) symbols, 30 kHz spacing, normal cyclic prefix, and 64 channel-sampling tones. The 1.92 MHz sampling grid is not a literal NR allocation grid: it produces per-slot scalar effective SINR by a linear mean of per-resource-element (RE) linear SINR over 14 symbols and 64 tones. Occupancy is represented separately as a scalar PRB count on a virtual 273 PRB, 100 MHz, 30 kHz reference carrier. PRB grants affect only resource accounting, never SINR; no PRB-to-tone interpolation or frequency-selective scheduling exists. Both carrier bandwidths are stamped in released artifacts. Numerology \(\mu=1\) gives a 0.5 ms slot and 100 ms shard interpretation, not measured runtime.

Radio-resource utilization efficiency (RUE) measures the fraction of available time-frequency and coding resources that delivers service~\cite{boccuzzi2025spectralefficiency}. Our extension separates scheduled, first-attempt-delivered, and wasted RUE, enabling partial-grant accounting. Let \(\eta_{\mathrm{BW}}=12N^{\max}_{\mathrm{PRB}}\Delta f/B=0.982\) and \(\eta_{\mathrm{CP}}=14/15=0.933\), where \(\Delta f\) and \(B\) are subcarrier spacing and carrier bandwidth. Let \(\mathcal W\) be a \(|\mathcal W|\)-slot window and \(\mathcal K_t\) the UEs scheduled at \(t\). For \(i\in\mathcal{K}_t\), \(\ind_{\mathrm{DL}}(t)\), \(N_{i,t}^{\mathrm{PRB}}\), \(N_{i,t}^{\mathrm{data}}\), \(u_{i,t}\), \(R_{\mathrm{code}}(u_{i,t})\), and binary \(q_{i,t}\) denote the downlink indicator, granted PRBs, data symbols, MCS, code rate, and first-attempt delivery, including timely URLLC delivery, respectively. With \(N^{\max}_{\mathrm{PRB}}=273\) and \(N_{\mathrm{sym}}=14\), define per-UE resource weight \(\phi_{i,t}\) and the three RUE components:
%For window \(\mathcal W\), scheduled UEs \(\mathcal K_t\), downlink mask \(\ind_{\mathrm{DL}}(t)\), grant \(N^{\mathrm{PRB}}_{i,t}\), data symbols \(N^{\mathrm{data}}_{i,t}\), code rate \(R_{\mathrm{code}}(u_{i,t})\), and first-attempt delivered fraction \(q_{i,t}\in[0,1]\), define
\begin{subequations}\label{eq:rue}
\begin{align}
\phi_{i,t}&=\ind_{\mathrm{DL}}(t)N^{\mathrm{PRB}}_{i,t}N^{\mathrm{data}}_{i,t}R_{\mathrm{code}}(u_{i,t}),\label{eq:rue-phi}\\
\RUE_{\mathcal W}^{\mathrm{sched}}&=\eta_{\mathrm{BW}}\eta_{\mathrm{CP}}
\frac{\sum_{t\in\mathcal W}\sum_{i\in\mathcal K_t}\phi_{i,t}}
{|\mathcal W|N^{\max}_{\mathrm{PRB}}N_{\mathrm{sym}}},\label{eq:rue-sched}\\
\RUE_{\mathcal W}^{\mathrm{good}}&=\eta_{\mathrm{BW}}\eta_{\mathrm{CP}}
\frac{\sum_{t\in\mathcal W}\sum_{i\in\mathcal K_t}q_{i,t}\phi_{i,t}}
{|\mathcal W|N^{\max}_{\mathrm{PRB}}N_{\mathrm{sym}}},\label{eq:rue-good}\\
\RUE_{\mathcal W}^{\mathrm{waste}}&=\RUE_{\mathcal W}^{\mathrm{sched}}-
\RUE_{\mathcal W}^{\mathrm{good}}.\label{eq:rue-waste}
\end{align}
\end{subequations}
Reported RUE uses five time-division-duplex (TDD)-aligned 40-slot periods (\(|\mathcal W|=200\)). Nonidle-window waste share is \(\WS_{\mathcal W}=\RUE^{\mathrm{waste}}_{\mathcal W}/\RUE^{\mathrm{sched}}_{\mathcal W}\). For nonnegative \(K\)-UE metric vector \(\bm y=(y_1,\ldots,y_K)\), Jain fairness index is \(J(\bm y)=(\sum_i y_i)^2/(K\sum_i y_i^2)\). The full-grid reference with 28/40 downlink slots, 11 data symbols, and MCS 27 gives \(0.982\cdot0.933\cdot(28/40)\cdot(11/14)\cdot0.92578=0.4665\), recovering the approximately 47\% reference in~\cite{boccuzzi2025spectralefficiency}. Attack loss and mitigation gain are \(L_{\mathrm{RUE}}=\RUE^{\mathrm{good}}_{\mathrm{honest}}-\RUE^{\mathrm{good}}_{\mathrm{attacked}}\) and \(G_{\mathrm{RUE}}=\RUE^{\mathrm{good}}_{\mathrm{policy}}-\RUE^{\mathrm{good}}_{\mathrm{guard}}\), respectively.

%Equations~\eqref{eq:rue-phi}--\eqref{eq:rue-waste} define the three RUE components. Here \(N^{\max}_{\mathrm{PRB}}=273\), \(N_{\mathrm{sym}}=14\), \(\eta_{\mathrm{BW}}=0.982\), and \(\eta_{\mathrm{CP}}=0.933\). Reported RUE uses TDD-aligned windows \(|\mathcal W|=40k\) with \(k=5\) in v1. We report \(\WS_{\mathcal W}=\RUE^{\mathrm{waste}}_{\mathcal W}/\max(\RUE^{\mathrm{sched}}_{\mathcal W},\epsilon)\), where \(\epsilon>0\) is a numerical stabilizer and idle windows map to zero, and for \(K\) users use Jain fairness \(J(\bm y)=(\sum_i y_i)^2/(K\sum_i y_i^2)\). A TDD-aligned full grid regression with 11 data symbols and MCS 27 gives $0.982\cdot0.933\cdot(28/40)\cdot(11/14)\cdot0.92578=0.4665$, recovering the approximately 47\% reference in~\cite{boccuzzi2025spectralefficiency}. We use \(L_{\mathrm{RUE}}=\RUE^{\mathrm{good}}_{\mathrm{honest}}-\RUE^{\mathrm{good}}_{\mathrm{attacked}}\) for attack loss and \(G_{\mathrm{RUE}}=\RUE^{\mathrm{good}}_{\mathrm{policy}}-\RUE^{\mathrm{good}}_{\mathrm{guard}}\) for mitigation gain.

A URLLC event is a packet-present slot and is successful only when first-attempt decode meets that slot's deadline; HARQ-aware later-attempt latency is outside the model. The pooled miss rate is missed packet-present slots divided by all packet-present slots. The Pareto axis called p99 is instead the 99th percentile of miss rates over contiguous 50-slot bins, with empty bins excluded. The PPO training constraint is a third statistic: mean per-slot failure.

\subsection{Splits, Selection, and Uncertainty}
Paired-leg blocks use deterministic five-fold splits: fold 0 is test,
fold 1 validation, and folds 2--4 training; all attacks and strengths
occur in each partition. The verifier uses class-weighted binary
cross-entropy, validation PR-AUC checkpointing, and per-ablation
\(\theta_{\mathrm{trust}}\) selected by Youden's index on 101 points in \([0,1]\). Frozen thresholds are
\(\{0.45,0.47,0.52,0.53,0.59\}\); the median is 0.52 and seed-0 replay uses 0.53. The verifier, threshold, and observation normalizer remain frozen during mitigation training and test.

Within-cell 95\% percentile-bootstrap intervals use 5,000
per-scenario/seed resamples; slots are not independent resampling units. Five seeds limit tail resolution. Pareto comparisons use empirical means with zero adjudication tolerance and \(10^{-12}\) frontier tolerance; ties and incomparabilities defer to the guard.

The harness uses table-based BLER and scalar grants; it excludes coded FEC, demodulator timing, FAPI/fronthaul, RF execution, waveform attacks, and RB- or PRG-indexed actions.

\section{Impact of Adversarial Feedback}
\label{sec:impact}
\begin{figure}[htbp]
\centering
\includegraphics[width=0.85\columnwidth]{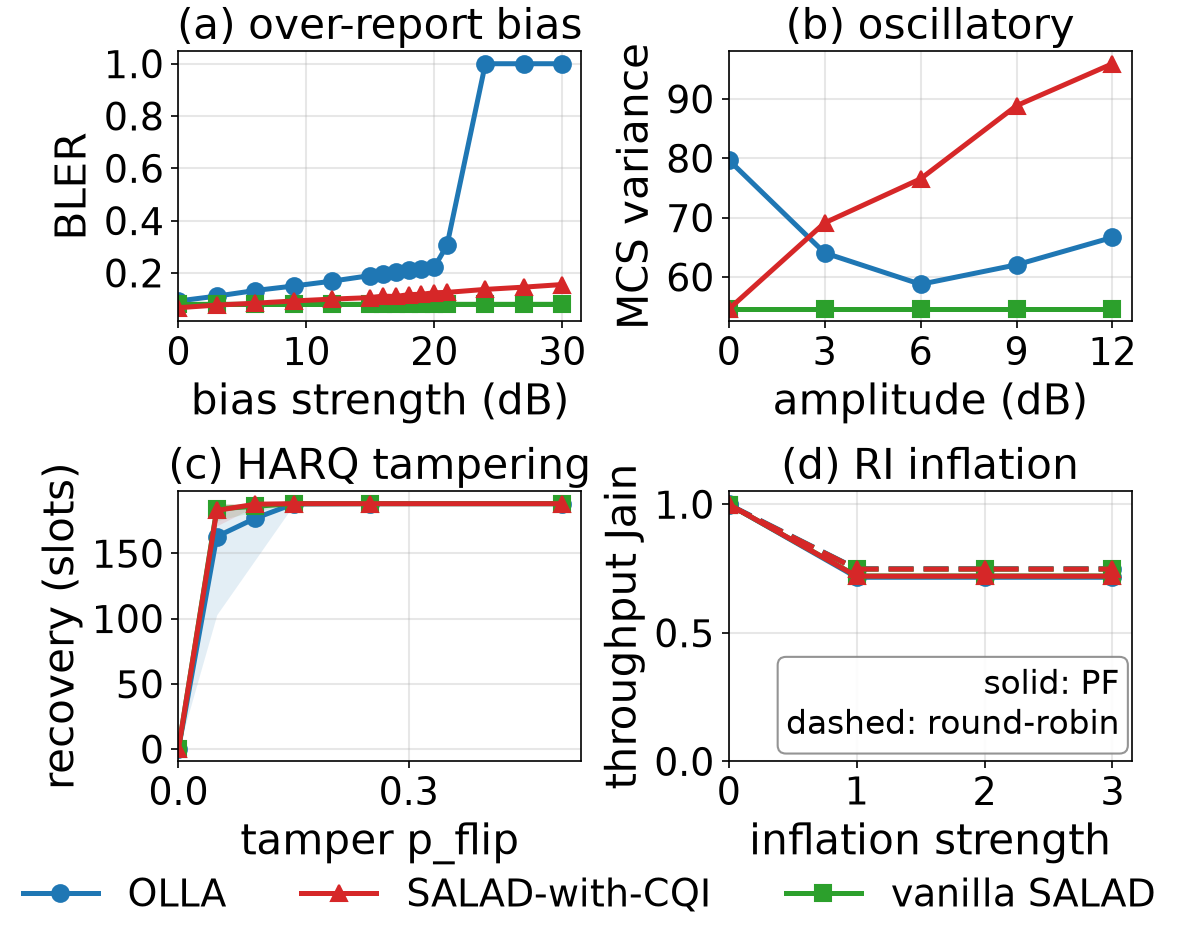}
\caption{Controller-path signatures across five paired seeds:
(a) over-report bias, (b) oscillatory MCS variance, (c) HARQ-tamper
recovery, and (d) RI-inflation fairness. Shading in (c) is the per-seed range.}
\label{fig:impact}
\end{figure}

\begin{figure}[htbp]
\centering
\includegraphics[width=0.85\columnwidth]{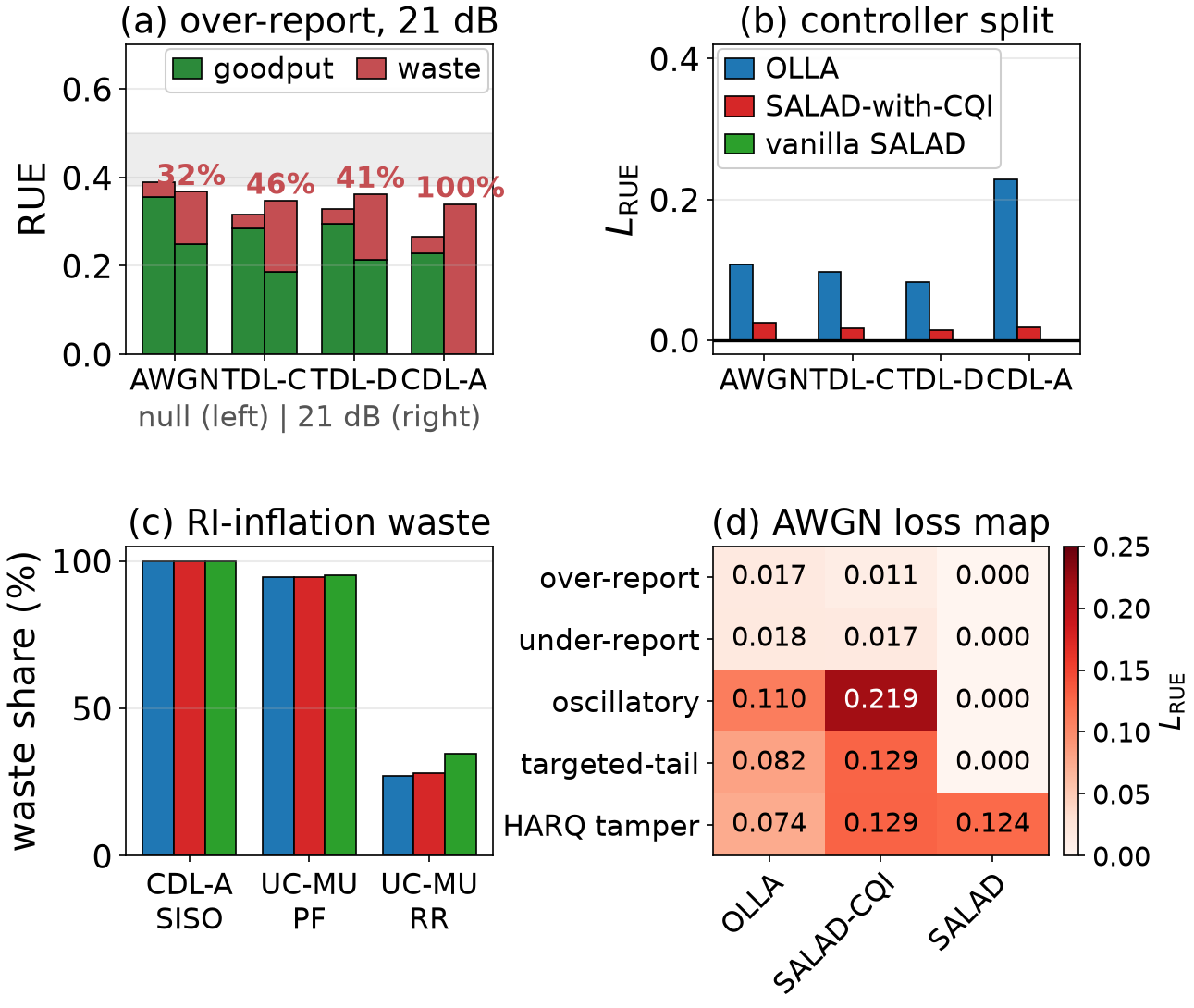}
\caption{RUE signatures at canonical strengths: scheduled RUE decomposed into first-attempt delivery and waste; over-report \(L_{\mathrm{RUE}}\); RI-inflation waste share; and AWGN controller-by-attack losses.}
\label{fig:ruefig}
\end{figure}

Table~\ref{tab:impact} and Figs.~\ref{fig:impact} and~\ref{fig:ruefig}
answer RQ1. Controller exposure follows consumed evidence rather than
average channel quality.

\begin{table*}[htbp]
\centering\footnotesize
\caption{Representative paired honest-versus-attacked measurements. \(L_{\mathrm{RUE}}>0\) denotes lost delivered efficiency.}
\label{tab:impact}
\setlength{\tabcolsep}{3pt}\renewcommand{\arraystretch}{1.02}
\begin{tabularx}{\textwidth}{p{0.18\textwidth}p{0.19\textwidth}X}
\toprule
Surface & Controller path & Measurement \\
\midrule
Over-report, 9 dB & OLLA/reported SINR & BLER 0.150/0.159/0.156/0.186 and waste share 13.9/17.0/16.9/21.8\% on AWGN/TDL-C/TDL-D/CDL-A. \\
Saturated over-report & OLLA/reported SINR & AWGN and TDL-C/D cross BLER 1.0 between 20 and 21 dB and remain there at 24--30 dB; CDL-A crosses between 17 and 18 dB and saturates by 20 dB. \\
Stationary versus dynamic bias & SALAD-with-CQI & At 21 dB stationary bias, \(L_{\mathrm{RUE}}=0.013\)--0.023 versus OLLA 0.082--0.227; at 9 dB oscillatory/targeted-tail corruption, BLER spans 0.346--0.504. \\
CSI-only MCS attacks & Vanilla SALAD & MCS traces are bit-identical to null for over/under-report, oscillatory, and targeted-tail inputs, but HARQ at \(p_{\mathrm{flip}}=0.25\) removes 0.124/0.129 \(\RUE^{\mathrm{good}}\) from vanilla/SALAD-with-CQI on AWGN. \\
RI inflation, strength 3 & Multi-user scheduler & Throughput Jain index changes 0.9993\(\to\)0.8312 under PF and 0.9946\(\to\)0.8474 under RR; PF amplifies the drop by 0.0209 in difference-in-differences. \\
\bottomrule
\end{tabularx}
\end{table*}

% README: \rb{Noteable per-run views, could replace with results. Trying to show we evaluated every ablation; below paragraphs are strongest claims.}
% Ryan: Removed for length
%OLLA's $1{:}9$ asymmetry yields a moderate-bias transient, then clip-limited failure: 9 dB over-schedules before compensation, while at 24 dB the 20 dB ceiling leaves residual bias and can starve ACKs. In \texttt{over\_report\_olla\_awgn\_9db\_s0}, first-25-slot BLER rises 0.08$\to$0.40 as offset approaches 8 dB, then tail decode recovers to 0.94; in the 24 dB trace, offset pins at 20 dB, tail BLER is 0.64, and tail decode 0.36. TDL-C/D 15 dB vignettes separate a 16$\to$11 median-MCS transition from a 2.5 index shift. These and \texttt{over\_report\_salad\_awgn\_9db\_s0}, \texttt{over\_report\_salad\_cqi\_awgn\_9db\_s0}, and \texttt{ri\_inflate\_olla\_ucmm\_s3\_sel0} are named in \texttt{data\_samples/}\datasetfootnote.

OLLA's asymmetric update first compensates moderate over-reporting and then reaches a clip-limited failure. At 9 dB it initially over-schedules before the offset catches up; at 24 dB the 20 dB ceiling leaves residual bias and can starve ACKs. The reliability cliff and conversion of grants into waste show why throughput alone is insufficient.

SALAD-with-CQI cancels constant bias on the evaluated traces, but alternating or event-concentrated lies arrive faster than its learned correction. Vanilla SALAD removes the direct CQI-to-MCS path, making its MCS trace bit-identical under CSI-only attacks, yet HARQ and RI/PMI remain authority-bearing inputs. Avoiding one field therefore displaces rather than removes the attack surface.

RI inflation reaches all host controllers through spatial scheduling. PF repeatedly allocates resources to the harmed UE because reduced delivered bits lower its moving-average service denominator; RR preserves equal PRB allocation. Under lockstep RI inflation, PF's fairness drop is 0.1681 versus RR's 0.1472, yielding a 0.0209 difference-in-differences; RR PRB Jain index remains \(1\) by construction while PF PRB Jain index falls to \(0.5661\). These mechanisms motivate heterogeneous verifier streams and separate radio-action evaluation.

\section{ZT-LA Evaluation}
\label{sec:evaluation}
\subsection{Verifier Evidence and Remaining Failures}
\label{sec:verifier-results}
Table~\ref{tab:verifier} reports primary per-cell metrics at frozen per-ablation thresholds. The ablations expose complementary coverage: channel reference detects CQI-carried attacks but not RI/PMI/HARQ, spatial evidence covers RI but not the other families, reported dynamics help PMI yet miss event-concentrated and displaced paths, and HARQ/BLER evidence observes damage only after it appears.

\begin{table*}[htbp]
\centering\scriptsize
\caption{Verifier evidence ablations: median (worst) per-cell false-accept rate (FAR), aggregate false-reject rate (FRR), and targeted-tail miss. Channel-reference and spatial streams are oracle-mediated.}
\label{tab:verifier}
\setlength{\tabcolsep}{2.2pt}\renewcommand{\arraystretch}{0.98}
\begin{tabular}{lccc@{\hspace{0.40in}}ccccc}
\toprule
Evidence & \makecell{CQI/\\SINR FAR} & \makecell{Oscillatory\\FAR} & \makecell{Tail\\FAR} & RI FAR & PMI FAR & HARQ FAR & FRR & \makecell{Tail\\miss}\\
\midrule
Reported & .018 (.921)&.787 (1)&.543 (.931)&.815 (.921)&.032 (.270)&.790 (1)&.248 (1)&.543 (.931)\\
HARQ/BLER & .354 (.953)&.152 (.942)&.160 (.401)&.240 (.971)&.259 (.866)&.000 (.182)&.697 (.929)&.160 (.401)\\
Channel ref. (oracle)&.000 (.028)&.000 (.028)&.000 (.000)&1 (1)&1 (1)&1 (1)&.000 (.015)&.000 (.000)\\
Spatial (oracle)&1 (1)&1 (1)&1 (1)&.000 (.500)&1 (1)&1 (1)&.000 (1)&1 (1)\\
Controller state&.087 (.870)&.108 (.914)&.093 (.286)&.096 (.939)&.089 (.888)&.338 (.973)&.876 (1)&.093 (.286)\\
Full MoE&\textbf{.000 (.034)}&\textbf{.000 (.049)}&\textbf{.000 (.000)}&\textbf{.000 (.500)}&.274 (.361)&.065 (.857)&\textbf{.000 (1)}&\textbf{.000 (.000)}\\
\bottomrule
\end{tabular}
\end{table*}
Full fusion has median FAR 0 on CQI/SINR, oscillatory, targeted-tail, and RI cells, aggregate median FRR 0, and targeted-tail miss 0 at median and worst. The targeted-tail denominator is 80,740 active event-window slots per seed. Remaining tails are material: median PMI/HARQ FAR is 0.274/0.065, worst HARQ FAR is 0.857, and isolated worst FRR is 1.000. The secondary slot-weighted held-out area under the receiver-operating-characteristic curve (ROC-AUC) is 0.9987 (per-seed range 0.99859--0.99870), with mean false-accept and false-reject rates 2.25\% and 0.31\%; the 1.94 million record count does not create independent replications. Raw HARQ histories of 5--20 slots move ROC-AUC only from 0.9987 to at most 0.9990 and improve worst HARQ FAR to 0.545; recurrent models were not evaluated because the feed-forward model already achieved high ROC-AUC.

%The secondary slot-weighted held-out ROC-AUC is 0.9987 (per-seed range 0.99859--0.99870), with mean false-accept and false-reject rates 2.25\% and 0.31\%; the 1.94 million record count does not create independent replications. Raw HARQ histories of 5--20 slots move AUC only from 0.9987 to at most 0.9990 and improve worst HARQ FAR to 0.545, recurrent models were not evaluated given strong casual performance. RQ2 is therefore answered conditionally: fusion covers several surfaces in median cells, but PMI/HARQ and honest-cell tails remain, and the result is an oracle upper bound.

\subsection{Mitigation Candidates and Offline Adjudication}
\label{sec:mitigation}
%\rb{TODO: Add \(f_{\mathrm{ch}}\) definition into RL results.}
%The compared wrappers and matched selection protocol are summarized in Table~\ref{tab:candidates}.

For learned-policy ablations, \(f_{\mathrm{ch}}\in\mathbb{R}^{6}\) is an optional oracle channel-selectivity block at each slot and UE, derived from the channel frequency response used to form \(x_t\): subcarrier-SINR standard deviation, 10th percentile, and range; lag-one Pearson correlation of the subcarrier-SINR vector; slot-to-slot mean-SINR change; and the count of subcarriers more than \(10\) dB below the slot mean. It augments only the learned-policy observation from 46 to 52 scalars and is not a verifier input. The compared wrappers and matched selection protocol are summarized in Table~\ref{tab:candidates}.

\begin{table*}[htbp]
\centering\scriptsize
\caption{Mitigation candidates and matched selection protocol. Every learned rung uses one training seed; held-out reporting uses five scenario seeds, so this is an exploratory candidate study rather than a multi-training-seed algorithm benchmark.}
\label{tab:candidates}
\setlength{\tabcolsep}{3pt}\renewcommand{\arraystretch}{1.03}
\begin{tabularx}{\textwidth}{
  p{0.27\textwidth}
  p{0.20\textwidth}
  @{\hspace{0.20in}}
  p{0.25\textwidth}
  X
}
\toprule
Candidate & Observation & Emitted action & Training and checkpoint selection \\
\midrule
%No defense / guard & Host action, $z_t$ & Host passthrough; or, under distrust, MCS 0 and rank $\min(r^{\mathrm{host}},1)$ & No learning; frozen verifier and per-seed threshold. \\
No defense / hard guard & Host action; \(z_t\) for guard & Host passthrough; or, when \(z_t\ge\theta_{\mathrm{trust}}\), MCS 3 and rank \(\min(r^{\mathrm{host}},1)\) & No learning; frozen verifier and per-seed threshold. \\
Bounded PPO $\pm f_{\mathrm{ch}}$ & 46 / 52 scalars & Four continuous outputs: trust-scaled $\pm4$-dB LUT residual, rank cap, probe, hold & Two 64-unit tanh actor/critic layers; 4,096 interactions/iteration; at most 2,500 iterations; checkpoint from a fixed 64-scenario non-test pool. \\
Unbounded PPO residual & 46 scalars & Same LUT-preserving action, but a \(\pm31\) dB residual bound, inert 60 dB report clip, no distrust falloff, and frozen duals. \\
DQN $\pm f_{\mathrm{ch}}$ & 46 / 52 scalars & 28 discrete residual levels; no rank, probe, or hold output & Two 64-unit tanh layers; 4,096 interactions/iteration; at most 1,500 iterations; same checkpoint pool. \\
\bottomrule
\end{tabularx}
\end{table*}
The unbounded residual tests whether trust-scaled bounds are too restrictive; DQN supplies an independent discrete learner; and the $\pm f_{\mathrm{ch}}$ pairs test whether explicit selectivity state is missing.

Of 996 cells, 18 MIMO cells are undefined, leaving 978 evaluable. A post-hoc envelope over all five learned candidates Pareto-dominates both non-learned references in 505 cells (51.6\%); excluding the unbounded candidate reduces the envelope to 336 cells (34.4\%). This envelope is computed from realized test outcomes and upper-bounds any single deployable policy. Separately, offline adjudication between the bounded residual and guard yields 273 residual-dominant, 383 guard-dominant, 322 tied/incomparable, and 18 undefined cells. Ties defer to guard, so 705 evaluable cells are guard-assigned; 126 of those are bit-exact passthrough. No online coverage classifier implements this assignment.

\begin{figure*}[htbp]
\centering
\includegraphics[width=0.62\textwidth]{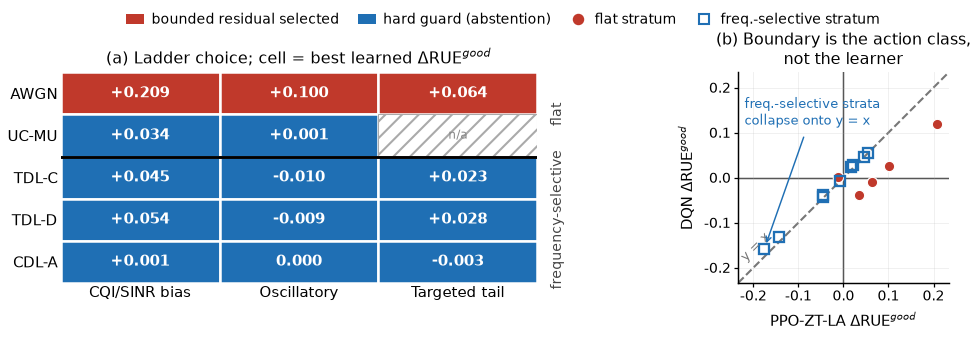}
\caption{Offline ladder adjudication for a 9 dB low-rate-URLLC OLLA slice. In (a), fill is the post-hoc Pareto assignment and each cell reports the best learned \(G_{\mathrm{RUE}}\) above the guard; the urban-canyon multi-user (UC-MU) targeted-tail cell is absent from Wheatley-CSI v1. The residual is assigned in 3 of 14 evaluable strata, all AWGN, while the guard is assigned throughout frequency-selective TDL-C/D and CDL-A. In (b), markers compare DQN and PPO delivered-efficiency gain; shape distinguishes flat from frequency-selective strata.}
\label{fig:ladder}
\end{figure*}

Across the 273 residual-dominant cells, \(G_{\mathrm{RUE}}\) ranges from 0.00202 to 0.20865. Figure~\ref{fig:ladder} shows a 14 stratum 9 dB, low-rate-URLLC OLLA slice: the residual wins three AWGN strata and the guard every frequency-selective stratum. TDL-C/D offer \(+0.045/+0.054\) delivered-efficiency gains but are rejected because p99 deadline miss worsens; flat urban-canyon multi-user operation similarly offers \(+0.034\) but fails the deadline axis. The DQN-versus-PPO panel places frequency-selective cells near the identity line, with maximum gap 0.017.

A concrete flat-cell case shows why learned admission can help: under AWGN oscillatory tampering with SALAD-with-CQI, nominal/guard/bounded-PPO BLER is 0.491/0.241/0.000, while guard/PPO \(\RUE^{\mathrm{good}}\) is 0.207/0.366. Under 9 dB multi-user bias, discrete DQN BLER spans 0.221--0.837 versus 0.011--0.026 for continuous PPO. Conversely, the positive fading and urban-canyon gains above are not admitted because they worsen p99 deadlines. These post-hoc guard assignments should not be read as verifier misses: on the cited targeted-tail surface, miss is zero, whereas the candidate action fails the joint Pareto criterion.

\begin{figure*}[htbp]
\centering
\includegraphics[width=0.62\textwidth]{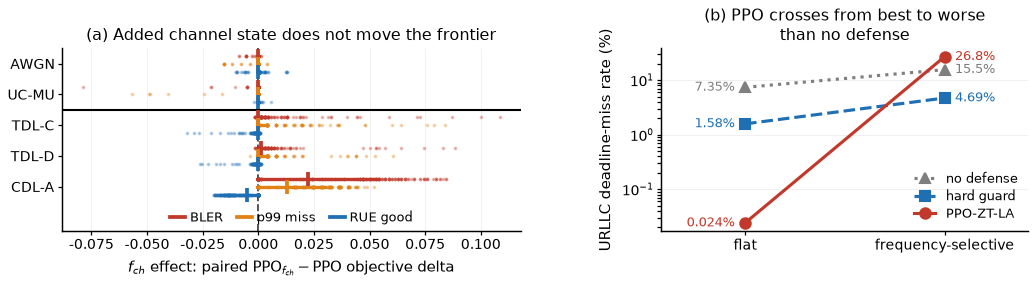}
\caption{Measured action-class boundary. (a) Paired
\(\mathrm{PPO}_{+f_{\mathrm{ch}}}-\mathrm{PPO}_{-f_{\mathrm{ch}}}\)
metric deltas; bars and ticks show interquartile ranges and medians. (b) Pooled first-attempt deadline-miss rates by regime. On attacked URLLC legs, bounded PPO+\(f_{\mathrm{ch}}\) misses \(31/129{,}000\approx0.024\%\) flat-regime packets but \(26.8\%\) under frequency selectivity.}
\label{fig:boundary}
\end{figure*}

%The base residual observation is wideband (Fig.~\ref{fig:boundary}). Adding the six oracle \(f_{\mathrm{ch}}\) scalars changes median objectives by 0 on AWGN, TDL-C, and urban-canyon multi-user cells; 
The base residual observation is wideband (Fig.~\ref{fig:boundary}). Adding \(f_{\mathrm{ch}}\) changes median objectives by 0 on AWGN, TDL-C, and urban-canyon multi-user cells; TDL-D BLER changes by +0.001, while CDL-A changes by +0.022 BLER, +0.013 p99 miss, and \(-0.005\) \(\RUE^{\mathrm{good}}\). DQN evaluations are bit-identical with and without \(f_{\mathrm{ch}}\). In the replay decode model, the transport block spans all retained layers and first-attempt decode is set by the minimum per-layer SINR. Raising one common operating point to recover goodput therefore over-schedules the weakest retained layer, whereas lowering it sacrifices efficiency across every retained RB; extra selectivity features cannot create the missing frequency-domain control variable. Under the evaluated models, splits, and single-seed training budgets, these controls are therefore consistent with a wideband-action boundary. They do not establish a formal impossibility or exclude better optimization and state representations.

RQ3 is therefore answered as an empirical boundary, not a deployable hybrid policy. The bounded residual can recover decoded efficiency at matched or better BLER/deadline metrics in selected flat-channel cells; the guard remains preferable in most cells and throughout the evaluated frequency-selective slice. A validation-frozen online selector and RB/PRG-indexed action remain future work.

\subsection{Forward-Compute Envelope}
Table~\ref{tab:timing} reports per-stage forward latency on an i9-14900K central processing unit (CPU). Across 15 scenarios and 30 repeats, feature extraction, verifier forward, and the in-environment PPO actor have 50th/99th-percentile (p50/p99) latencies of 35.92/40.21, 1.69/4.41, and 253.67/730.27~\(\mu\)s, respectively. These stages were timed separately; their medians are not an end-to-end latency distribution. The actor p99 exceeds the 500-\(\mu\)s slot. The actor is evaluated on every PPO slot; a decoded nominal action bypasses only the replay re-decode. A separate bare batch sweep shows an RTX 4090 graphics processing unit (GPU) advantage only at large batches. These numbers are a host-specific compute envelope, not a real-time deployment claim.

%Table~\ref{tab:timing} reports i9-14900K CPU per-stage forward measurements, over 15 scenarios and 30 repeats are 35.92/40.21 \(\mu\)s for batched feature extraction amortized per slot, 1.69/4.41 \(\mu\)s for verifier forward, and 253.67/730.27 \(\mu\)s for the in-environment per-slot PPO actor (p50/p99). These stages were timed separately; their medians are not an end-to-end latency distribution. Actor p99 exceeds the 500-\(\mu\)s slot, trusted slots bypass the actor, and operational mixture latency was not measured. A separate bare on-device batch sweep gives different batch-1 timing and RTX 4090 GPU advantage only at large batches. These numbers are a host-specific compute envelope, not a real-time deployment claim.

\begin{table}[htbp]
\centering\scriptsize
\caption{Forward-compute envelope on i9-14900K/RTX 4090; median (p99) \(\mu\)s. Only ratios are portable.}
\label{tab:timing}
\setlength{\tabcolsep}{3pt}
\begin{tabular}{lccc}
\toprule
CPU stage & PPO & DQN & DQN+$f_{\mathrm{ch}}$\\
\midrule
Features&35.9 (40.2)&35.6 (37.3)&35.6 (36.4)\\
Verifier&1.7 (4.4)&1.9 (5.1)&1.4 (4.4)\\
Actor&253.7 (730.3)&126.5 (369.1)&123.4 (208.2)\\
\midrule
Batch actor, CPU/GPU & PPO & DQN & DQN+$f_{\mathrm{ch}}$\\
1&153.5/407.4&58.7/140.6&61.7/141.7\\
256&3.55/1.59&0.65/0.56&0.66/0.56\\
1024&1.25/0.39&0.30/0.14&0.32/0.14\\
GPU speedup @1024&3.2$\times$&2.2$\times$&2.3$\times$\\
\bottomrule
\end{tabular}
\end{table}

\section{Discussion and Limitations}
\label{sec:discussion}
ZT-LA's measured contribution is conditional scheduling authority, not a waveform-level security mechanism. The paired harness isolates scheduler consequences, but channel-reference and spatial evidence are exact current-slot oracles, the residual observes oracle state directly, and two lag-zero features consume information unavailable before a real slot decision. Replacing these signals with delayed/noisy Sounding Reference Signal (SRS)- or Demodulation Reference Signal (DMRS)-derived evidence may materially change FAR, FRR, and mitigation performance.

The remaining validity limits are also operational. Deadline accounting is first-attempt only; the p99 metric is a percentile of 50-slot-bin miss rates, whereas training optimizes a mean-failure surrogate. Five scenario seeds and one training seed per learned rung give limited tail and optimizer-variance resolution. Pareto verdicts use point estimates with effectively zero tolerance and are computed post hoc on test outcomes. The simulator uses table BLER, scalar grants, and weakest-layer decoding; it doesn't execute coding, transport-block refitting, HARQ-process timing, RF attacks, or RB-indexed actions. Forward timing excludes complete scheduler and PHY paths.

% README: \rb{Current draft does not introduce Aerial Framework and ACAR cuPHY and cuMAC O-DU due to density, though they implement the RB/PRG-RB functions missing in Sionna.  
These limitations define the next experiment: shift all gating evidence to causally available \(t-1\) or earlier quantities, replace oracle streams with measured and uncertainty-calibrated reference-signal estimates, train and freeze a coverage selector on validation data, and expose RB/PRG-indexed rate, allocation, and precoding actions. End-to-end validation should then compare that system with the guard under executed GPU-accelerated coded-PHY outcomes~\cite{barker2026timessparecharacterizinggpuaccelerated} and joint timing. Until then, the supported conclusion is limited to the evaluated oracle-mediated, scalar-action architecture.

\section{Conclusion}
\label{sec:conclusion}
Receiver feedback is scheduler authority, not ground truth. Paired effect injection shows that vulnerability follows consumed evidence: OLLA saturates, SALAD-with-CQI fails dynamically, and CQI-agnostic SALAD remains exposed through HARQ and spatial feedback. ZT-LA separates verification from action; its oracle-mediated verifier has zero median FAR on four attack surfaces, zero aggregate median FRR, and zero targeted-tail miss at median and worst, while material PMI/HARQ and honest-cell tails remain. A five-candidate post-hoc envelope dominates both baselines in 505 of 978 cells, but offline bounded-residual/guard adjudication assigns 273/705 cells and is not a runtime selector. Residual-dominant cells gain up to 0.209 \(\RUE^{\mathrm{good}}\) over the guard. Within the evaluated architecture and training budgets, frequency-selective failures are consistent with insufficient wideband action granularity. Trustworthy prevention therefore requires causal evidence, validation-frozen selection, and actions that match the affected time-frequency dimension.

\end{document}